\documentclass[11pt,a4paper]{article}
\usepackage[margin=26mm]{geometry}
\usepackage{amsmath,amssymb}
\usepackage{graphicx}
\usepackage{booktabs,multirow}
\usepackage[font=small,labelfont=bf]{caption}
\usepackage{placeins}
\usepackage[numbers,sort&compress]{natbib}
\usepackage[colorlinks=true,allcolors=blue]{hyperref}
\hypersetup{
  pdftitle={Observational Constraints on Two-Component Dark Energy with Joint GRB Calibration},
  pdfauthor={Jianfeng Meng, Xiaofeng Yang, Yunliang Ren, Hanyu Shi, Bohao Wang, Jingze Li, Kang Jiao, Xiongwei Liu},
  pdfkeywords={Two-component dark energy, CPL parameterization, Gamma-ray bursts, Amati relation, Bayesian model comparison}
}
\newcommand{\doi}[1]{\mbox{DOI~\href{https://doi.org/#1}{\nolinkurl{#1}}}}

\title{\bfseries Observational Constraints on Two-Component\\
  Dark Energy with Joint GRB Calibration}
\author{%
  Jianfeng Meng\textsuperscript{1,2},\quad
  Xiaofeng Yang\textsuperscript{1,}\thanks{Corresponding author, e-mail: \href{mailto:xfyang@henu.edu.cn}{xfyang@henu.edu.cn}},\quad
  Yunliang Ren\textsuperscript{1,3},\quad
  Hanyu Shi\textsuperscript{1},\\[3pt]
  Bohao Wang\textsuperscript{1,2},\quad
  Jingze Li\textsuperscript{1,2},\quad
  Kang Jiao\textsuperscript{1},\quad
  Xiongwei Liu\textsuperscript{2}\\[9pt]
  \small\textsuperscript{1}School of Physics and Electronics, Henan University, Kaifeng 450046, China\\
  \small\textsuperscript{2}School of Physics and Astronomy, China West Normal University, Nanchong 637002, China\\
  \small\textsuperscript{3}School of Physical Science and Technology, Xinjiang University, Urumqi 830046, China}
\date{}

\begin{document}
\raggedbottom
\maketitle

\begin{abstract}
We constrain a two-component dark energy model using GOLD120 GRB, CC, Pantheon+SH0ES supernovae, and DESI DR2 BAO. Cosmological and Amati relation parameters are fitted jointly. The CPL parameterization is included for comparison, with $\Lambda$CDM and $w$CDM as reference models. The two-component parameters remain degenerate, and the current data do not clearly distinguish the individual components. Bayesian evidence favors the two-component model over CPL by $\ln B_{12,\mathrm{CPL}}\simeq2.0$ for both constant and evolving Amati relations, while $\Lambda$CDM has higher evidence than both models. AIC mildly favors CPL over the two-component model. Allowing Amati evolution gives $\ln(Z_{\rm evolving}/Z_{\rm constant})=4.54$--$5.10$ across the four cosmologies and lowers AIC by approximately 11. The Amati intercept increases with redshift, whereas the slope is consistent with no evolution. The inferred cosmological parameters are nearly the same for the two Amati relations. However, GRB selection effects may contribute to the observed redshift dependence of the intercept.
\end{abstract}

\section{Introduction}

The discovery of accelerated cosmic expansion from Type Ia supernovae established dark energy as a central problem in cosmology \cite{Riess1998,Perlmutter1999}. A cosmological constant provides a simple description of the observations, but the physical origin of the acceleration remains uncertain \cite{Peebles2003,Copeland2006}. Different dark energy models can produce similar expansion histories, making it important to examine both their statistical support and whether their additional parameters can be distinguished by current data.

The Chevallier--Polarski--Linder (CPL) parameterization describes an evolving dark energy equation of state (EoS) \cite{Chevallier2001,Linder2003}. An alternative description divides dark energy into two separately conserved components with constant EoS. Their relative contributions change with redshift, producing an evolving effective EoS. Assisted quintessence \cite{Kim2005}, scalar field models supplemented by a cosmological constant \cite{ScalarLambda2025}, and quintom scenarios \cite{Cai2010} provide broader theoretical motivation for considering multiple dark energy components. Here we focus on a phenomenological model with two separately conserved components.

Many studies have investigated observational constraints on two-component dark energy. Gong and Chen compared the two-component model $X_1X_2$CDM with several single-component dark energy models \cite{Gong2007}. Wang and Chen compared multicomponent dark energy models with CPL, assuming equal present-day density fractions for the individual components \cite{Wang2021}. Chen et al. investigated the implications of two-component dark energy for the Hubble tension by fixing $w=-1$ for one component and varying the EoS and fractional density of the other \cite{Chen2026}. Li et al. combined Type Ia supernovae with GRBs standardized using X-ray and optical afterglow plateau correlations to constrain the $X_1X_2$CDM model \cite{Li2024}. They found similar values of $w_1$ and $w_2$, raising the question of whether current observations can distinguish the two dark-energy components. Their GRB correlations were calibrated using Gaussian process reconstructions of $H(z)$. In the present work, we calibrate the Amati relation jointly with the cosmological parameters.

The Amati relation connects the rest-frame spectral peak energy and isotropic energy of long GRBs \cite{Amati2002,Amati2006}, providing a potential distance probe beyond the redshift range of most Type Ia supernovae. Since isotropic energy is calculated from the observed bolometric fluence and the luminosity distance, the calibration of the Amati relation can depend on the assumed cosmological model \cite{WangReview2015,Wang2017}. Several methods have been proposed to calibrate GRB correlations using independent distance indicators \cite{Liang2008,Demianski2017,Li2023}. Alternatively, the Amati relation parameters and cosmological parameters can be constrained simultaneously, accounting for their mutual degeneracies and the intrinsic scatter of the relation \cite{Wang2017,Cao2025}. Possible redshift evolution of the Amati relation introduces additional calibration freedom. Wang et al. jointly constrained cosmology and an evolving Amati intercept and slope \cite{Wang2017}. Instrumental and selection effects can also produce apparent evolution \cite{Dainotti2018}, so an empirical redshift trend requires careful physical interpretation. The Fermi sample of Wang and Liang provides the starting catalogue for our GRB selection \cite{Wang2024}. Consistency studies of related Fermi samples further highlight the importance of calibration treatment \cite{Cao2025}.

In this work, we combine the GOLD120 GRB sample, 31 cosmic chronometer (CC) measurements, Pantheon+SH0ES supernovae, and DESI DR2 BAO. We jointly constrain the cosmological parameters and the parameters of the Amati relation. We compare the two-component $X_1X_2$CDM model with CPL and examine whether current observations can distinguish the two dark energy components. We also investigate the possible redshift evolution of the Amati intercept and slope and its implications for cosmological constraints.

\section{Methodology}
\subsection{Cosmological models}

We assume a spatially flat Friedmann--Lema\^itre--Robertson--Walker (FLRW) universe with pressureless matter and dark energy,
\begin{equation}
 \begin{aligned}
 E^2(z)&\equiv\frac{H^2(z)}{H_0^2}\\
       &=\Omega_m(1+z)^3+(1-\Omega_m)X(z),\quad X(0)=1,
 \end{aligned}
 \label{eq:background}
\end{equation}
where $\Omega_m$ denotes the total matter density parameter. For $\Lambda$CDM, $w$CDM models and CPL parameterization, respectively,
\begin{equation}
 \begin{aligned}
 X_\Lambda(z)&=1,\qquad X_w(z)=(1+z)^{3(1+w)},\\
 X_{\rm CPL}(z)&=(1+z)^{3(1+w_0+w_a)}
  \exp\!\left[-\frac{3w_a z}{1+z}\right].
 \end{aligned}
\end{equation}

In the two-component dark energy model $X_1X_2$CDM \cite{Gong2007}, we assume that the two components obey separate continuity equations and have constant equations of state $w_1$ and $w_2$. Let $f$ denote the present-day fraction of the total dark energy density contributed by the component with EoS $w_1$. Then
\begin{gather}
 \Omega_{x1}=(1-\Omega_m)f,\quad \Omega_{x2}=(1-\Omega_m)(1-f),\\
 \begin{aligned}
 X_{12}(z)={}&f(1+z)^{3(1+w_1)}\\
              &+(1-f)(1+z)^{3(1+w_2)},
 \end{aligned}
 \label{eq:mixture}
\end{gather}
where $\Omega_{x1}$ and $\Omega_{x2}$ are the present-day density parameters of the two components, and $X_{12}(z)$ is the total dark energy density normalized to its present-day value. We impose $0\leq f\leq1$ and adopt $w_1 \leq w_2$. At redshift $z$, the fractional contribution of the $w_1$ component to the total dark energy density and the effective EoS are
\begin{align}
 F_1(z)&=\frac{f(1+z)^{3(1+w_1)}}{X_{12}(z)},\\
 w_{\rm eff}(z)&=F_1(z)w_1+[1-F_1(z)]w_2.
 \label{eq:weff}
\end{align}
These definitions satisfy $X_{12}(0)=1$ and $F_1(0)=f$.

\subsection{Observational data}

The starting GRB catalogue is the GOLD sample assembled from 15 years of \textit{Fermi}/GBM observations \cite{Wang2024}. For each event we use its measured redshift $z$, rest-frame spectral peak energy $E_{p,i}$, bolometric fluence $S_{\rm bolo}$, and their measurement uncertainties. We impose the quality criterion
\begin{equation}
 \frac{\sigma_{S_{\rm bolo}}}{S_{\rm bolo}}\leq 1.
 \label{eq:quality}
\end{equation}
It removes GRB 091020, 130702A, and 170903A. The retained sample contains 120 events over $0.0785\leq z\leq5.6$. We refer to this selection as GOLD120.

The Amati relation connects the rest-frame peak energy $E_{p,i}$ and the isotropic energy $E_{{\rm iso},i}$ \cite{Amati2002}. For each GRB, the isotropic energy is
\begin{equation}
 E_{{\rm iso},i}=\frac{4\pi d_L^2(z_i)S_{{\rm bolo},i}}{1+z_i}.
\end{equation}
Define
\begin{equation}
 \begin{aligned}
 x_i&=\log_{10}\!\left(\frac{E_{p,i}}{300\,\mathrm{keV}}\right),\\
 y_i(\boldsymbol\theta)&=\log_{10}\!\left(\frac{E_{{\rm iso},i}(\boldsymbol\theta)}{\mathrm{erg}}\right).
 \end{aligned}
\end{equation}
The constant Amati relation is $y=a_0+b_0x+\epsilon$, where $\epsilon$ has intrinsic standard deviation $\sigma_{\rm int}$ in the $y$ direction. The parameters $(a_0, b_0, \sigma_{\rm int})$ are fitted simultaneously with the cosmological parameters. For the evolving case we use
\begin{align}
 g_i&=\log_{10}(1+z_i)-\overline{\log_{10}(1+z)},\\
 a(z_i)&=a_0+\alpha g_i,\qquad b(z_i)=b_0+\beta g_i,\\
 y_i&=a(z_i)+b(z_i) x_i+\epsilon_i.
 \label{eq:evolvingamati}
\end{align}
Here $\overline{\log_{10}(1+z)}$ denotes the unweighted sample mean of $\log_{10}(1+z_i)$ over the GOLD120. The resulting pivot, $z_\star=10^{\overline{\log_{10}(1+z)}}-1=1.4435759$, is fixed by the GOLD120 sample. $a_0$ and $b_0$ are the intercept and slope at $z=z_\star$.

The conditional variance and residual are
\begin{align}
 V_i&=\sigma_{\rm int}^2+\sigma_{y,i}^2+b^2(z_i)\sigma_{x,i}^2,\\
 R_i&=y_i(\boldsymbol\theta)-a(z_i)-b(z_i)x_i.
\end{align}
where
\begin{equation}
 \sigma_{x,i}=\frac{\sigma_{E_{p,i}}}{E_{p,i}\ln10},\qquad
 \sigma_{y,i}=\frac{\sigma_{S_i}}{S_i\ln10}.
\end{equation}
The GRB likelihood, motivated by regression with errors on both axes and extra dispersion \cite{Agostini2005}, is given by
\begin{equation}
 \ln\mathcal L_{\rm GRB}=-\frac12\sum_{i=1}^{120}\left[\frac{R_i^2}{V_i}+\ln(2\pi V_i)\right].
 \label{eq:grblike}
\end{equation}

We use the Pantheon+ data and covariance release with the SH0ES calibrator treatment \cite{Scolnic2022,Brout2022,Riess2022}. From the released rows we retain objects satisfying $z_{\mathrm{HD}} > 0.01$ or the calibrator flag. We use the full DESI DR2 BAO \cite{DESI2025}, comprising 13 measurements of $D_M(z)/r_d$, $D_H(z)/r_d$, and $D_V(z)/r_d$ with their released covariance matrix\footnote{\url{https://github.com/CobayaSampler/bao_data/tree/master/desi_bao_dr2}}. The sound horizon $r_d$ is sampled as a free parameter.

The chronometer method infers the expansion rate from differential galaxy ages through $H(z)=-(1+z)^{-1}dz/dt$ \cite{Jimenez2002}. We use a CC compilation containing 31 $H(z)$ measurements over $0.07 \leq z \leq 1.965$ \cite{Moresco2024,Jiao2025,Meng2026,Zhang2014,Jimenez2003,Moresco2012,Moresco2016,Ratsimbazafy2017,Stern2010,Tomasetti2023,Moresco2015,Jimenez2023,Wang2026,Loubser32025,Loubser2025,Pradhan2026}, as listed in Table~\ref{tab:table1}. The covariance of this CC compilation was constructed from the LUDB release\footnote{\url{https://github.com/MauLoHdz/LUDB/tree/main/Data/CC}} \cite{Lopez2025}. For the 24 retained LUDB measurements, we extract the corresponding submatrix. For the three strongly correlated measurements at $z=(0.46,0.67,0.83)$ \cite{Loubser32025}, the measured expansion rates are $(88.48,\allowbreak119.45,\allowbreak108.28)\,\mathrm{km\,s^{-1}\,Mpc^{-1}}$. Their statistical and systematic uncertainties are $(0.57,\allowbreak6.39,\allowbreak10.07)$ and $(12.32,\allowbreak16.64,\allowbreak15.08)$, respectively. We form
\begin{equation}
 \sigma_i=\sqrt{\sigma_{i,\mathrm{stat}}^2+\sigma_{i,\mathrm{sys}}^2},\qquad
 C^{\mathrm L}_{ij}=\rho_{ij}\sigma_i\sigma_j,
 \label{eq:loubserconstruction}
\end{equation}
using the published correlation
\begin{equation}
 \boldsymbol\rho=\begin{pmatrix}
 1&0.932&0.830\\
 0.932&1&0.776\\
 0.830&0.776&1
 \end{pmatrix}.
 \label{eq:loubsercorrelation}
\end{equation}
The resulting block is
\begin{equation}
 \mathbf C^{\mathrm L}=\begin{pmatrix}
 152.1073&204.88699&185.62074\\
 204.88699&317.7217&250.81790\\
 185.62074&250.81790&328.8113
 \end{pmatrix}
 \label{eq:loubsercovariance}
\end{equation}

The remaining four measurements are represented by the diagonal block.

\begin{table}[htbp]
\small
\caption{31-point CC compilation used in this work. $H(z)$ and $\sigma_H$ are in ${\rm km\,s^{-1}\,Mpc^{-1}}$. The data span $z=0.07\text{--}1.965$ using various differential age methods: full spectral fitting (F), D4000 (D), Machine Learning (ML), and D4000-based Bayesian age inference. A dagger marks the four measurements represented by the diagonal block. The asterisk marks the revised $z=0.09$ data.}
\label{tab:table1}
\centering
\setlength{\tabcolsep}{2pt}
\begin{tabular*}{\linewidth}{@{\extracolsep{\fill}}ccccl@{}}
\toprule
$z$ & $H(z)$ & $\sigma_H$ & Method & Reference \\
\midrule
0.07 & 69.0   & 19.6  & F  & Zhang et al. \cite{Zhang2014} \\
0.09$^{*}$ & 72   & 13  & F  & Jimenez et al. \cite{Jimenez2003} \\
0.12 & 68.6   & 26.2  & F  & Zhang et al. \cite{Zhang2014} \\
0.1791 & 75   & 4   & D  & Moresco et al. \cite{Moresco2012} \\
0.1993 & 75   & 5   & D  & Moresco et al. \cite{Moresco2012} \\
0.20 & 72.9   & 29.6  & F  & Zhang et al. \cite{Zhang2014} \\
0.28 & 88.8   & 36.6  & F  & Zhang et al. \cite{Zhang2014} \\
0.3519 & 83   & 14  & D  & Moresco et al. \cite{Moresco2012} \\
0.3802 & 83.0   & 13.5  & D  & Moresco et al. \cite{Moresco2016} \\
0.4004 & 77.0   & 10.2  & D  & Moresco et al. \cite{Moresco2016} \\
0.4247 & 87.1   & 11.2  & D  & Moresco et al. \cite{Moresco2016} \\
0.4497 & 92.8   & 12.9  & D  & Moresco et al. \cite{Moresco2016} \\
0.47 & 89   & 49.6  & F  & Ratsimbazafy et al. \cite{Ratsimbazafy2017} \\
0.4783 & 80.9   & 9   & D  & Moresco et al. \cite{Moresco2016} \\
0.48 & 97   & 62  & F  & Stern et al. \cite{Stern2010} \\
0.5929 & 104  & 13  & D  & Moresco et al. \cite{Moresco2012} \\
0.6797 & 92   & 8   & D  & Moresco et al. \cite{Moresco2012} \\
0.7812 & 105  & 12  & D  & Moresco et al. \cite{Moresco2012} \\
0.8754 & 125  & 17  & D  & Moresco et al. \cite{Moresco2012} \\
0.88 & 90   & 40  & F  & Stern et al. \cite{Stern2010} \\
1.037 & 154  & 20  & D  & Moresco et al. \cite{Moresco2012} \\
1.26 & 135  & 65  & F  & Tomasetti et al. \cite{Tomasetti2023} \\
1.363 & 160  & 33.6  & D  & Moresco \cite{Moresco2015} \\
1.965 & 186.5  & 50.4  & D  & Moresco \cite{Moresco2015} \\
0.120$^{\dagger}$ & 71.33  & 4.20  & F  & Wang et al. \cite{Wang2026} \\
0.460 & 88.48  & 12.33 & D  & Loubser \cite{Loubser32025} \\
0.5$^{\dagger}$ & 72.1   & 34.7  & D  & Loubser et al. \cite{Loubser2025} \\
0.650$^{\dagger}$ & 93.68  & 30.22 & D+Bayes  & Pradhan et al. \cite{Pradhan2026} \\
0.670 & 119.45 & 17.82 & D  & Loubser \cite{Loubser32025} \\
0.75$^{\dagger}$ & 105.0  & 10.8  & ML & Jimenez et al. \cite{Jimenez2023} \\
0.830 & 108.28 & 18.13 & D  & Loubser \cite{Loubser32025} \\
\bottomrule
\end{tabular*}
\end{table}

For each dataset of the supernova, BAO, and CC,
\begin{equation}
 \begin{aligned}
 \ln\mathcal L_j=-\frac12\big[&
 \boldsymbol r_j^{\mathsf T}C_j^{-1}\boldsymbol r_j+\ln\det C_j\\
 &+N_j\ln(2\pi)\big].
 \end{aligned}
 \label{eq:gauss}
\end{equation}
The joint likelihood is
\begin{equation}
 \ln\mathcal L=\ln\mathcal L_{\rm GRB}+\ln\mathcal L_{\rm SN}+\ln\mathcal L_{\rm BAO}+\ln\mathcal L_{\rm CC}.
 \label{eq:joint}
\end{equation}

\subsection{Sampling and model comparison}

We employ the MCMC analysis in the \texttt{emcee} package \cite{Mackey2013}. We report the Akaike information criterion (AIC)
\begin{equation}
 \mathrm{AIC}=-2\ln\mathcal L_{\max}+2k.
\end{equation}
For model $M$, the Bayesian evidence and the Bayes factor are defined as \cite{Trotta2008}
\begin{equation}
 \begin{aligned}
 Z_M&=\int \mathcal L(\boldsymbol\theta\mid M)
  \pi(\boldsymbol\theta\mid M)\,d\boldsymbol\theta,\\
 \ln B_{AB}&=\ln Z_A-\ln Z_B.
 \end{aligned}
\end{equation}
We evaluate $Z_M$ using nested sampling, implemented in \texttt{dynesty} \cite{Speagle2020}.

\FloatBarrier
\section{Results}
\subsection{Cosmological constraints}

\begin{figure*}[tbp]
\centering
\includegraphics[width=\linewidth]{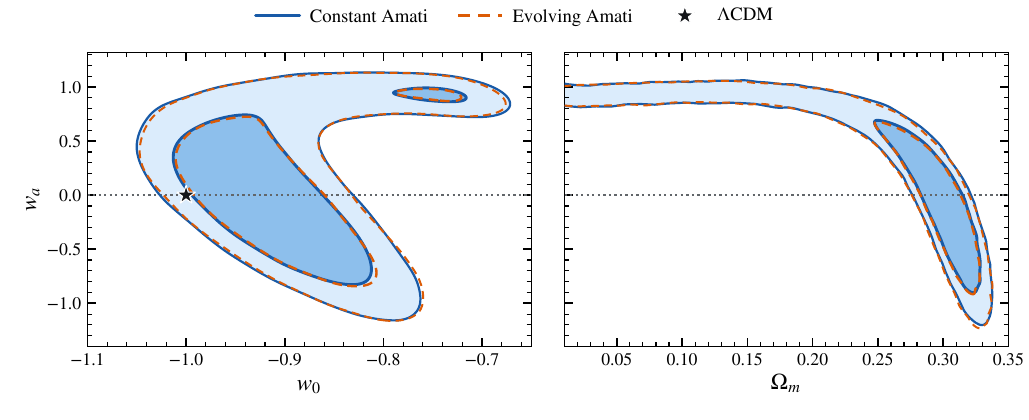}
\caption{Joint 68\% and 95\% credible regions in the $(w_0,w_a)$ and $(\Omega_m,w_a)$ planes for the CPL model. The solid blue and dashed orange contours denote the constant and evolving Amati relations, respectively. The star marks the $\Lambda$CDM point $(w_0,w_a)=(-1,0)$.}
\label{fig:figure1}
\end{figure*}

Table~\ref{tab:table2} reports the constraints of principal scale and matter parameters. The Amati calibration constraints are listed in Table~\ref{tab:table3}. The dark energy constraints are summarized in Table~\ref{tab:table4}. As shown in Fig.~\ref{fig:figure1}, the credible intervals for $w_a$ include zero in both Amati treatments.

\begin{table}[htbp]
\small
\caption{Cosmological constraints of principal scale and matter parameters (medians and 68\% intervals). Units are $\mathrm{km\,s^{-1}\,Mpc^{-1}}$ for $H_0$ and Mpc for $r_d$.}
\label{tab:table2}
\centering
\setlength{\tabcolsep}{1.5pt}
\renewcommand{\arraystretch}{1.52}
\begin{tabular*}{\linewidth}{@{\extracolsep{\fill}}lccc@{}}
\toprule
Model & $H_0$ & $\Omega_m$ & $r_d$\\
\midrule
\multicolumn{4}{@{}l}{\emph{Constant Amati}} \\
$\Lambda$CDM & $72.790^{+0.923}_{-0.911}$ & $0.3045^{+0.0078}_{-0.0077}$ & $138.751^{+1.908}_{-1.873}$ \\
$w$CDM & $72.459^{+0.940}_{-0.924}$ & $0.2987^{+0.0085}_{-0.0084}$ & $137.997^{+1.948}_{-1.911}$ \\
CPL & $72.472^{+0.952}_{-0.943}$ & $0.2966^{+0.0184}_{-0.0648}$ & $137.991^{+1.942}_{-1.907}$ \\
$X_1X_2$CDM & $72.525^{+0.939}_{-0.930}$ & $0.2916^{+0.0110}_{-0.0176}$ & $137.948^{+1.943}_{-1.906}$ \\
\midrule
\multicolumn{4}{@{}l}{\emph{Evolving Amati}} \\
$\Lambda$CDM & $72.807^{+0.927}_{-0.913}$ & $0.3036^{+0.0078}_{-0.0076}$ & $138.811^{+1.906}_{-1.886}$ \\
$w$CDM & $72.473^{+0.936}_{-0.926}$ & $0.2978^{+0.0086}_{-0.0084}$ & $138.035^{+1.938}_{-1.914}$ \\
CPL & $72.472^{+0.954}_{-0.943}$ & $0.2964^{+0.0182}_{-0.0592}$ & $138.041^{+1.948}_{-1.916}$ \\
$X_1X_2$CDM & $72.533^{+0.943}_{-0.934}$ & $0.2908^{+0.0110}_{-0.0169}$ & $137.993^{+1.947}_{-1.916}$ \\
\bottomrule
\end{tabular*}
\end{table}

\begin{table}[htbp]
\small
\caption{Amati calibration constraints (medians and 68\% intervals). Evolving $a_0, b_0$ are defined at $z_\star=1.4435759$, $\sigma_{\rm int}$ is in dex.}
\label{tab:table3}
\centering
\setlength{\tabcolsep}{1.5pt}
\renewcommand{\arraystretch}{1.52}
\begin{tabular*}{\linewidth}{@{\extracolsep{\fill}}lccc@{}}
\toprule
Model & $a_0$ & $b_0$ & $\sigma_{\rm int}$\\
\midrule
\multicolumn{4}{@{}l}{\emph{Constant Amati}} \\
$\Lambda$CDM & $52.813^{+0.058}_{-0.058}$ & $1.274^{+0.127}_{-0.128}$ & $0.582^{+0.042}_{-0.038}$ \\
$w$CDM & $52.809^{+0.058}_{-0.058}$ & $1.274^{+0.127}_{-0.128}$ & $0.582^{+0.042}_{-0.038}$ \\
CPL & $52.809^{+0.058}_{-0.058}$ & $1.274^{+0.127}_{-0.128}$ & $0.582^{+0.042}_{-0.038}$ \\
$X_1X_2$CDM & $52.808^{+0.058}_{-0.058}$ & $1.273^{+0.127}_{-0.128}$ & $0.582^{+0.042}_{-0.038}$ \\
\midrule
\multicolumn{4}{@{}l}{\emph{Evolving Amati}} \\
$\Lambda$CDM & $52.827^{+0.061}_{-0.061}$ & $1.064^{+0.140}_{-0.139}$ & $0.555^{+0.040}_{-0.036}$ \\
$w$CDM & $52.822^{+0.062}_{-0.061}$ & $1.066^{+0.141}_{-0.141}$ & $0.555^{+0.040}_{-0.036}$ \\
CPL & $52.822^{+0.061}_{-0.061}$ & $1.065^{+0.140}_{-0.139}$ & $0.555^{+0.040}_{-0.036}$ \\
$X_1X_2$CDM & $52.822^{+0.061}_{-0.061}$ & $1.065^{+0.140}_{-0.139}$ & $0.554^{+0.040}_{-0.036}$ \\
\bottomrule
\end{tabular*}
\end{table}

\begin{table}[htbp]
\small
\caption{Constraints on the dark energy parameters of $w$CDM, CPL, and $X_1X_2$CDM for the constant and evolving Amati relations (medians and 68\% intervals). For $X_1X_2$CDM, the present-day effective EoS, $w_{\rm eff}(0)=fw_1+(1-f)w_2$, is derived from the joint posterior.}
\label{tab:table4}
\centering
\setlength{\tabcolsep}{1.5pt}
\renewcommand{\arraystretch}{1.52}
\begin{tabular*}{\linewidth}{@{\extracolsep{\fill}}lccc@{}}
\toprule
Model & Parameter & Constant Amati & Evolving Amati \\
\midrule
$w$CDM & $w$ & $-0.928^{+0.039}_{-0.040}$ & $-0.927^{+0.039}_{-0.040}$\\
\midrule
\multirow[c]{2}{*}{CPL} & $w_0$        & $-0.906^{+0.076}_{-0.059}$ & $-0.905^{+0.074}_{-0.058}$\\
 & $w_a$ & $0.031^{+0.744}_{-0.498}$ & $0.016^{+0.728}_{-0.494}$\\
\midrule
\multirow[c]{4}{*}{$X_1X_2$CDM} & $f$ & $0.408^{+0.422}_{-0.324}$ & $0.400^{+0.428}_{-0.317}$\\
 & $w_1$ & $-1.129^{+0.166}_{-0.673}$ & $-1.131^{+0.168}_{-0.670}$\\
 & $w_2$ & $-0.797^{+0.314}_{-0.105}$ & $-0.798^{+0.298}_{-0.104}$\\
 & $w_{\rm eff}(0)$ & $-0.936^{+0.048}_{-0.049}$ & $-0.936^{+0.047}_{-0.049}$\\
\bottomrule
\end{tabular*}
\end{table}

\begin{figure}[htbp]
\centering
\includegraphics[width=\linewidth]{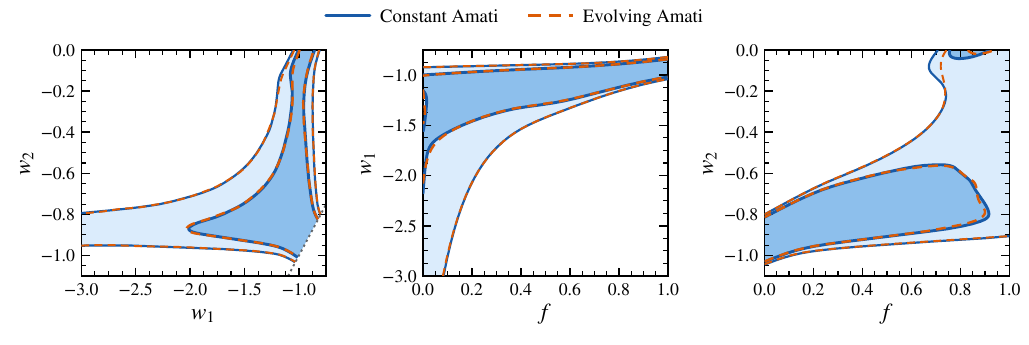}
\caption{Posterior distributions for $X_1X_2$CDM in the $(w_1,w_2)$, $(f,w_1)$, and $(f,w_2)$ planes, from left to right (68\% and 95\% regions). Blue solid and orange dashed contours correspond to the constant and evolving Amati relations, respectively. The gray dotted line in the left panel marks $w_1=w_2$, where the model reduces to $w$CDM.}
\label{fig:figure2}
\end{figure}

The present-day dark energy fraction $f$ is poorly constrained, with $f=0.408^{+0.422}_{-0.324}$ and $0.400^{+0.428}_{-0.317}$ for the constant and evolving Amati relations, respectively. Figure~\ref{fig:figure2} shows a degeneracy between $w_1$ and $w_2$, suggesting that the current data are insufficient to clearly distinguish between the two dark energy components. The EoS of a subdominant component is less tightly constrained.

\begin{figure}[htbp]
\centering
\includegraphics[width=0.84\linewidth]{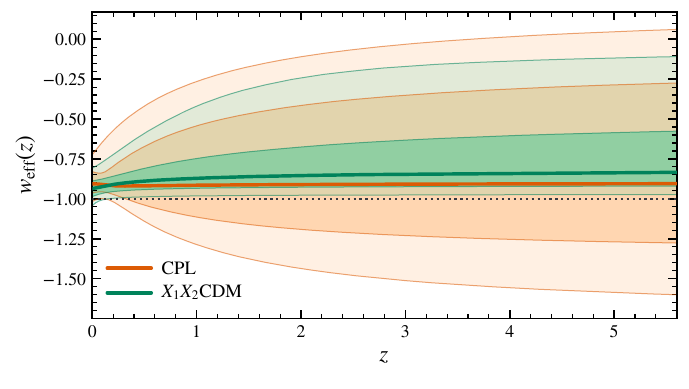}%
\caption{Effective dark energy EoS for CPL (orange) and the two-component model (green) with constant Amati calibration. Curves show posterior medians, darker and lighter bands denote 68\% and 95\% intervals. The horizontal dotted line marks $w=-1$. The corresponding results for the evolving Amati relation are similar and are omitted for clarity.}
\label{fig:figure3}
\end{figure}

Figure~\ref{fig:figure3} shows the effective dark energy EoS as a function of redshift for CPL (orange) and the two-component model (green), assuming constant Amati calibration. The solid curves show posterior medians, while the darker and lighter bands represent 68\% and 95\% credible intervals. At low redshift, the two models give similar equations of state, with the two-component model yielding $w_{\rm eff}(0)=-0.936^{+0.048}_{-0.049}$. As redshift increases, the CPL median remains nearly constant, whereas the two-component median becomes less negative.

\subsection{Model comparison}

Table~\ref{tab:table5} presents $-2\ln\mathcal L_{\max}$, AIC differences relative to $\Lambda$CDM, and log Bayesian evidences. For constant Amati, the log Bayes factors relative to $\Lambda$CDM are $-1.893\pm0.284$ for $w$CDM, $-3.760\pm0.251$ for CPL, and $-1.743\pm0.233$ for $X_1X_2$CDM. With evolving Amati, they are $-1.337\pm0.328$, $-3.474\pm0.381$, and $-1.431\pm0.297$, respectively. As shown in the left panel of Fig.~\ref{fig:figure5}, $\Lambda$CDM has the highest Bayesian evidence among the four cosmological models for both Amati relations.

The comparison between the two main extensions gives
\begin{align}
 \ln B_{12,\mathrm{CPL}}&=2.017\pm0.167\quad\text{(constant Amati)},\\
 \ln B_{12,\mathrm{CPL}}&=2.043\pm0.279\quad\text{(evolving Amati)}.
 \label{eq:mainbf}
\end{align}
These correspond to Bayes factors of approximately 7.5 and 7.7 in favor of $X_1X_2$CDM over CPL for the constant and evolving Amati relations, respectively. AIC gives a different relative assessment. The two-component model has one more parameter than CPL, yielding $\mathrm{AIC}_{12}-\mathrm{AIC}_{\rm CPL}\simeq2.07$ and $2.08$ for constant and evolving Amati, respectively. These positive differences mildly favor CPL.

\begin{table}[htbp]
\small
\caption{Comparison of the cosmological models under the constant and evolving Amati relations. For each calibration, $\Delta\mathrm{AIC}$ is calculated relative to $\Lambda$CDM. Errors on $\ln Z$ represent numerical uncertainties.}
\label{tab:table5}
\centering
\setlength{\tabcolsep}{1.5pt}
\renewcommand{\arraystretch}{1.16}
\begin{tabular*}{\linewidth}{@{\extracolsep{\fill}}lccc@{}}
\toprule
Model & $-2\ln\mathcal L_{\max}$ & $\Delta$AIC & $\ln Z$\\
\midrule
\multicolumn{4}{@{}l}{\emph{Constant Amati}} \\
$\Lambda$CDM & $-1327.099$ & --- & $636.292\pm0.211$\\
$w$CDM & $-1330.399$ & $-1.300$ & $634.399\pm0.189$\\
CPL & $-1330.465$ & $+0.634$ & $632.532\pm0.135$\\
$X_1X_2$CDM & $-1330.399$ & $+2.700$ & $634.549\pm0.098$\\
\midrule
\multicolumn{4}{@{}l}{\emph{Evolving Amati}} \\
$\Lambda$CDM & $-1342.084$ & --- & $640.831\pm0.278$\\
$w$CDM & $-1345.492$ & $-1.408$ & $639.494\pm0.173$\\
CPL & $-1345.567$ & $+0.517$ & $637.357\pm0.260$\\
$X_1X_2$CDM & $-1345.492$ & $+2.592$ & $639.400\pm0.103$\\
\bottomrule
\end{tabular*}
\end{table}

\subsection{Redshift evolution of the Amati relation}

\begin{figure}[htbp]
\centering
\includegraphics[width=0.75\linewidth]{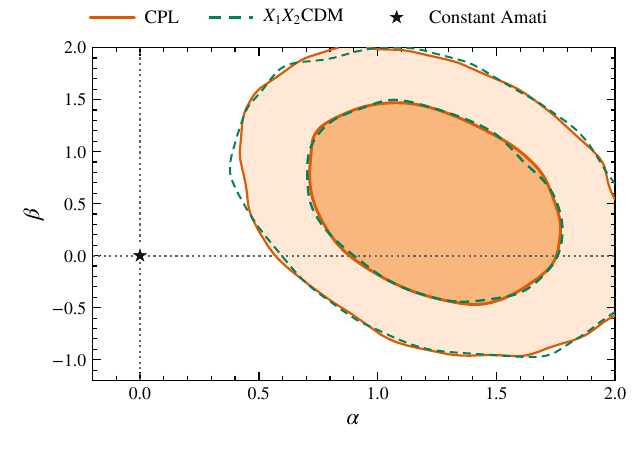}
\caption{Overlaid joint intercept- and slope-evolution posteriors for CPL (orange solid) and $X_1X_2$CDM (green dashed). The star at $(\alpha,\beta)=(0,0)$ marks the constant Amati relation.}
\label{fig:figure4}
\end{figure}

Table~\ref{tab:table6} lists the constraints on the redshift evolution of the Amati intercept and slope. In all four cosmological models, the intercept increases with redshift, with $\alpha\simeq1.23$. For $X_1X_2$CDM, we obtain $\alpha=1.229^{+0.347}_{-0.357}$ and $\beta=0.507^{+0.629}_{-0.634}$. The 68\% credible interval for $\beta$ includes zero in all four models. Figure~\ref{fig:figure4} shows that the joint posterior contours of $\alpha$ and $\beta$ for CPL and $X_1X_2$CDM overlap almost completely.

\begin{figure}[htbp]
\centering
\includegraphics[width=\linewidth]{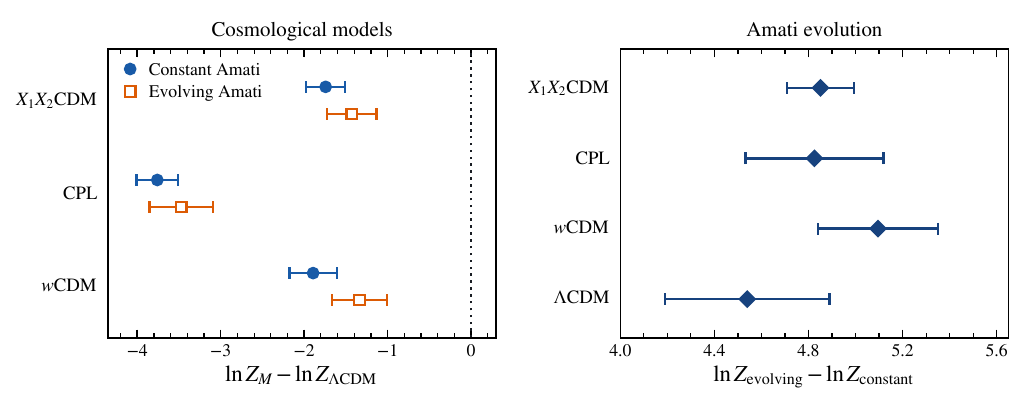}
\caption{Bayesian comparisons. Left: each cosmological extension relative to $\Lambda$CDM. Right: evolving relative to constant Amati at fixed cosmology. Error bars represent numerical uncertainties in the log Bayes factors.}
\label{fig:figure5}
\end{figure}

The Bayesian evidence favors the evolving Amati relation over the constant one in all four cosmological models. As shown in the right panel of Fig.~\ref{fig:figure5}, the log Bayes factors range from 4.54 to 5.10. Allowing the intercept and slope to evolve with redshift also reduces the AIC by approximately 11.

\begin{table}[htbp]
\small
\caption{Constraints on the redshift evolution parameters of the Amati relation (medians and 68\% credible intervals). The differences in AIC and $\ln Z$ are calculated for the evolving relation relative to the constant one at fixed cosmological model. Errors on $\Delta\ln Z$ represent numerical uncertainties.}
\label{tab:table6}
\centering
\setlength{\tabcolsep}{1.5pt}
\renewcommand{\arraystretch}{1.52}
\begin{tabular*}{\linewidth}{@{\extracolsep{\fill}}lcccc@{}}
\toprule
Model & $\alpha$ & $\beta$ & $\Delta$AIC & $\Delta\ln Z$\\
\midrule
$\Lambda$CDM & $1.230^{+0.349}_{-0.357}$ & $0.496^{+0.627}_{-0.635}$ & $-10.985$ & $4.539\pm0.349$\\
$w$CDM & $1.229^{+0.349}_{-0.357}$ & $0.508^{+0.628}_{-0.635}$ & $-11.093$ & $5.096\pm0.256$\\
CPL & $1.230^{+0.348}_{-0.357}$ & $0.506^{+0.626}_{-0.638}$ & $-11.102$ & $4.825\pm0.293$\\
$X_1X_2$CDM & $1.229^{+0.347}_{-0.357}$ & $0.507^{+0.629}_{-0.634}$ & $-11.093$ & $4.851\pm0.142$\\
\bottomrule
\end{tabular*}
\end{table}

\FloatBarrier
\section{Discussion and Conclusions}

We constrained CPL and two-component dark energy models using GOLD120 GRBs, CC, Pantheon+SH0ES, and DESI DR2 BAO. The current data do not clearly distinguish two separate dark energy components.

The log Bayes factors favoring the two-component model over CPL are $2.017\pm0.167$ and $2.043\pm0.279$ for constant and evolving Amati, respectively. However, $\Lambda$CDM has higher evidence than either extension. AIC mildly favors CPL, with $\mathrm{AIC}_{12}-\mathrm{AIC}_{\rm CPL}=2.07$--$2.08$.

The evolving Amati relation is favored in all four cosmological models, with $\ln(Z_{\rm evolving}/Z_{\rm constant})=4.54$--$5.10$ and an AIC reduction of approximately 11. We find a positive redshift dependence of the Amati intercept, whereas the slope is consistent with no evolution. The two Amati relations yield very similar constraints on the dark energy parameters. In particular, the present-day effective EoS of the two-component model is $w_{\rm eff}(0)=-0.936^{+0.048}_{-0.049}$ for the constant Amati relation and $-0.936^{+0.047}_{-0.049}$ for the evolving one.

The apparent redshift evolution of the Amati relation may partly reflect observational selection. More luminous GRBs are generally easier to detect at high redshift, which can change the observed correlation \cite{Ghirlanda2008,Dainotti2018}. We also neglect possible correlations between the measurement errors in spectral peak energy and fluence \cite{Cabrera2007}. Although the data favor the adopted evolving Amati relation, this preference does not demonstrate that the underlying physical relation changes with redshift.

\section*{Acknowledgements}
\begingroup\raggedright
This work was supported by the National SKA Program of China (Grants Nos. 2022SKA0110200 and 2022SKA0110203). This work was also supported by Xiaofeng Yang's ZHISHAN Distinguished Professor startup funding of Henan University.
\par\endgroup

\clearpage
\bibliographystyle{unsrtnat}
\bibliography{references}

@article{Wang2024,
    author = {{Wang}, Huifeng and {Liang}, Nan},
    title = {{Constraints from Fermi observations of long gamma-ray bursts on cosmological parameters}},
    journal = {Mon. Not. Roy. Astron. Soc.},
    volume = {533},
    pages = {743-755},
    year = {2024},
    doi = {10.1093/mnras/stae1825}
}

@misc{Moresco2024,
    author = {{Moresco}, Michele},
    title = {{Measuring the expansion history of the Universe with cosmic chronometers}},
    year = {2024},
    howpublished = {\href{https://arxiv.org/abs/2412.01994}{arXiv:2412.01994}},
    eprint = {2412.01994},
    archivePrefix = {arXiv},
    primaryClass = {astro-ph.CO}
}

@article{Jiao2025,
    author = {{Jiao}, Kang and {Zhang}, Tong-Jie and {Gao}, Liang and {Chen}, Yun},
    title = {{FLRW kinematic-induced measurement of the Hubble constant from Cosmic Chronometer and redshift drift observations}},
    journal = {Phys. Dark Univ.},
    volume = {50},
    pages = {102143},
    year = {2025},
    doi = {10.1016/j.dark.2025.102143}
}

@misc{Meng2026,
    author = {{Meng}, Jianfeng and {Yang}, Xiaofeng and {Ren}, Yunliang and {Wang}, Bohao and {Li}, Jingze and {Jiao}, Kang and {Liu}, Xiongwei},
    title = {{Studies on the dark sector interaction from joint analysis of cosmological probes}},
    year = {2026},
    howpublished = {\href{https://arxiv.org/abs/2609.04746}{arXiv:2609.04746}},
    eprint = {2609.04746},
    archivePrefix = {arXiv},
    primaryClass = {astro-ph.CO}
}

@article{Zhang2014,
    author = {{Zhang}, Cong and {Zhang}, Han and {Yuan}, Shuo and {Liu}, Siqi and {Zhang}, Tong-Jie and {Sun}, Yan-Chun},
    title = {{Four new observational H(z) data from luminous red galaxies in the Sloan Digital Sky Survey data release seven}},
    journal = {Res. Astron. Astrophys.},
    volume = {14},
    pages = {1221-1233},
    year = {2014},
    doi = {10.1088/1674-4527/14/10/002}
}

@article{Jimenez2003,
    author = {{Jimenez}, Raul and {Verde}, Licia and {Treu}, Tommaso and {Stern}, Daniel},
    title = {{Constraints on the Equation of State of Dark Energy and the Hubble Constant from Stellar Ages and the Cosmic Microwave Background}},
    journal = {Astrophys. J.},
    volume = {593},
    pages = {622-629},
    year = {2003},
    doi = {10.1086/376595}
}

@article{Moresco2012,
    author = {{Moresco}, M. and others},
    title = {{Improved constraints on the expansion rate of the Universe up to z $\sim 1.1$ from the spectroscopic evolution of cosmic chronometers}},
    journal = {JCAP},
    volume = {2012},
    pages = {006},
    year = {2012},
    doi = {10.1088/1475-7516/2012/08/006}
}

@article{Moresco2016,
    author = {{Moresco}, Michele and {Pozzetti}, Lucia and {Cimatti}, Andrea and {Jimenez}, Raul and {Maraston}, Claudia and {Verde}, Licia and {Thomas}, Daniel and {Citro}, Annalisa and {Tojeiro}, Rita and {Wilkinson}, David},
    title = {{A 6\% measurement of the Hubble parameter at z$\sim 0.45$: direct evidence of the epoch of cosmic re-acceleration}},
    journal = {JCAP},
    volume = {2016},
    pages = {014},
    year = {2016},
    doi = {10.1088/1475-7516/2016/05/014}
}

@article{Ratsimbazafy2017,
    author = {{Ratsimbazafy}, A.~L. and {Loubser}, S.~I. and {Crawford}, S.~M. and {Cress}, C.~M. and {Bassett}, B.~A. and {Nichol}, R.~C. and {V{\"a}is{\"a}nen}, P.},
    title = {{Age-dating luminous red galaxies observed with the Southern African Large Telescope}},
    journal = {Mon. Not. Roy. Astron. Soc.},
    volume = {467},
    pages = {3239-3254},
    year = {2017},
    doi = {10.1093/mnras/stx301}
}

@article{Stern2010,
    author = {{Stern}, Daniel and {Jimenez}, Raul and {Verde}, Licia and {Kamionkowski}, Marc and {Stanford}, S. Adam},
    title = {{Cosmic chronometers: constraining the equation of state of dark energy. I: H(z) measurements}},
    journal = {JCAP},
    volume = {2010},
    pages = {008},
    year = {2010},
    doi = {10.1088/1475-7516/2010/02/008}
}

@article{Tomasetti2023,
    author = {{Tomasetti}, E. and {Moresco}, M. and {Borghi}, N. and {Jiao}, K. and {Cimatti}, A. and {Pozzetti}, L. and {Carnall}, A.~C. and {McLure}, R.~J. and {Pentericci}, L.},
    title = {{A new measurement of the expansion history of the Universe at z = 1.26 with cosmic chronometers in VANDELS}},
    journal = {Astron. Astrophys.},
    volume = {679},
    pages = {A96},
    year = {2023},
    doi = {10.1051/0004-6361/202346992}
}

@article{Moresco2015,
    author = {{Moresco}, M.},
    title = {{Raising the bar: new constraints on the Hubble parameter with cosmic chronometers at z $\sim 2$.}},
    journal = {Mon. Not. Roy. Astron. Soc.},
    volume = {450},
    pages = {L16-L20},
    year = {2015},
    doi = {10.1093/mnrasl/slv037}
}

@article{Jimenez2023,
    author = {{Jimenez}, Raul and {Moresco}, Michele and {Verde}, Licia and {Wandelt}, Benjamin D.},
    title = {{Cosmic chronometers with photometry: a new path to H(z)}},
    journal = {JCAP},
    volume = {2023},
    pages = {047},
    year = {2023},
    doi = {10.1088/1475-7516/2023/11/047}
}

@article{Wang2026,
    author = {{Wang}, Ze-fan and {Lei}, Lei and {Fan}, Yi-zhong},
    title = {{New H(z) Measurement at Redshift = 0.12 with DESI Data Release 1}},
    journal = {Astrophys. J.},
    volume = {1003},
    pages = {81},
    year = {2026},
    doi = {10.3847/1538-4357/ae610a}
}

@article{Loubser32025,
    author = {{Loubser}, S. Ilani},
    title = {{Measuring the expansion history of the Universe with DESI cosmic chronometers}},
    journal = {Mon. Not. Roy. Astron. Soc.},
    volume = {544},
    pages = {3064-3075},
    year = {2025},
    doi = {10.1093/mnras/staf1939}
}

@article{Loubser2025,
    author = {{Loubser}, S. Ilani and {Alabi}, Adebusola B. and {Hilton}, Matt and {Ma}, Yin-Zhe and {Tang}, Xin and {Hatamkhani}, Narges and {Cress}, Catherine and {Skelton}, Rosalind E. and {Nkosi}, S. Andile},
    title = {{An independent estimate of H(z) at z = 0.5 from the stellar ages of brightest cluster galaxies}},
    journal = {Mon. Not. Roy. Astron. Soc.},
    volume = {540},
    pages = {3135-3149},
    year = {2025},
    doi = {10.1093/mnras/staf915}
}

@misc{Pradhan2026,
    author = {{Pradhan}, Swaraj and {Renard}, Pablo and {Gaztanaga}, Enrique and {Siudek}, Malgorzata and {Moutard}, Thibaud},
    title = {{Towards Bayesian Photometric Cosmic Chronometers: Application to VIPERS}},
    year = {2026},
    howpublished = {\href{https://arxiv.org/abs/2606.07298}{arXiv:2606.07298}},
    eprint = {2606.07298},
    archivePrefix = {arXiv},
    primaryClass = {astro-ph.GA}
}

@article{Gong2007,
    author = {{Gong}, Yan and {Chen}, Xuelei},
    title = {{Two-component model of dark energy}},
    journal = {Phys. Rev. D},
    volume = {76},
    pages = {123007},
    year = {2007},
    doi = {10.1103/PhysRevD.76.123007}
}

@article{DESI2025,
    author = {{Abdul Karim}, M. and others},
    title = {{DESI DR2 results. II. Measurements of baryon acoustic oscillations and cosmological constraints}},
    journal = {Phys. Rev. D},
    volume = {112},
    pages = {083515},
    year = {2025},
    doi = {10.1103/tr6y-kpc6}
}

@article{Scolnic2022,
    author = {{Scolnic}, Dan and others},
    title = {{The Pantheon+ Analysis: The Full Data Set and Light-curve Release}},
    journal = {Astrophys. J.},
    volume = {938},
    pages = {113},
    year = {2022},
    doi = {10.3847/1538-4357/ac8b7a}
}

@article{Brout2022,
    author = {{Brout}, Dillon and others},
    title = {{The Pantheon+ Analysis: Cosmological Constraints}},
    journal = {Astrophys. J.},
    volume = {938},
    pages = {110},
    year = {2022},
    doi = {10.3847/1538-4357/ac8e04}
}

@article{Riess2022,
    author = {{Riess}, Adam G. and others},
    title = {{A Comprehensive Measurement of the Local Value of the Hubble Constant with 1 km s$^{-1}$ Mpc$^{-1}$ Uncertainty from the Hubble Space Telescope and the SH0ES Team}},
    journal = {Astrophys. J. Lett.},
    volume = {934},
    pages = {L7},
    year = {2022},
    doi = {10.3847/2041-8213/ac5c5b}
}

@article{Jimenez2002,
    author = {{Jimenez}, Raul and {Loeb}, Abraham},
    title = {{Constraining Cosmological Parameters Based on Relative Galaxy Ages}},
    journal = {Astrophys. J.},
    volume = {573},
    pages = {37-42},
    year = {2002},
    doi = {10.1086/340549}
}

@article{Amati2002,
    author = {{Amati}, L. and others},
    title = {{Intrinsic spectra and energetics of BeppoSAX Gamma-Ray Bursts with known redshifts}},
    journal = {Astron. Astrophys.},
    volume = {390},
    pages = {81-89},
    year = {2002},
    doi = {10.1051/0004-6361:20020722}
}

@misc{Agostini2005,
    author = {{D'Agostini}, G.},
    title = {{Fits, and especially linear fits, with errors on both axes, extra variance of the data points and other complications}},
    year = {2005},
    howpublished = {\href{https://arxiv.org/abs/physics/0511182}{arXiv:physics/0511182}},
    eprint = {physics/0511182},
    archivePrefix = {arXiv},
    primaryClass = {physics.data-an}
}

@article{Lopez2025,
    author = {{Lopez-Hernandez}, Mauricio and {De-Santiago}, Josue},
    title = {{Is there a dynamical tendency in H $_{0}$ with late time measurements?}},
    journal = {JCAP},
    volume = {2025},
    pages = {026},
    year = {2025},
    doi = {10.1088/1475-7516/2025/03/026}
}

@misc{Mackey2013,
    author = {{Foreman-Mackey}, Daniel and {Hogg}, David W. and {Lang}, Dustin and {Goodman}, Jonathan},
    title = {{emcee: The MCMC Hammer}},
    year = {2013},
    howpublished = {\href{https://arxiv.org/abs/1202.3665}{arXiv:1202.3665}},
    eprint = {1202.3665},
    archivePrefix = {arXiv},
    primaryClass = {astro-ph.IM}
}

@article{Trotta2008,
    author = {{Trotta}, Roberto},
    title = {{Bayes in the sky: Bayesian inference and model selection in cosmology}},
    journal = {Contemporary Physics},
    volume = {49},
    pages = {71-104},
    year = {2008},
    doi = {10.1080/00107510802066753}
}

@article{Speagle2020,
    author = {{Speagle}, Joshua S.},
    title = {{DYNESTY: a dynamic nested sampling package for estimating Bayesian posteriors and evidences}},
    journal = {Mon. Not. Roy. Astron. Soc.},
    volume = {493},
    pages = {3132-3158},
    year = {2020},
    doi = {10.1093/mnras/staa278}
}

@article{Riess1998,
    author = {{Riess}, Adam G. and others},
    title = {{Observational Evidence from Supernovae for an Accelerating Universe and a Cosmological Constant}},
    journal = {Astron. J.},
    volume = {116},
    pages = {1009-1038},
    year = {1998},
    doi = {10.1086/300499}
}

@article{Perlmutter1999,
    author = {{Perlmutter}, S. and others},
    title = {{Measurements of {\ensuremath{\Omega}} and {\ensuremath{\Lambda}} from 42 High-Redshift Supernovae}},
    journal = {Astrophys. J.},
    volume = {517},
    pages = {565-586},
    year = {1999},
    doi = {10.1086/307221}
}

@article{Peebles2003,
    author = {{Peebles}, P.~J. and {Ratra}, Bharat},
    title = {{The cosmological constant and dark energy}},
    journal = {Reviews of Modern Physics},
    volume = {75},
    pages = {559-606},
    year = {2003},
    doi = {10.1103/RevModPhys.75.559}
}

@article{Copeland2006,
    author = {{Copeland}, Edmund J. and {Sami}, M. and {Tsujikawa}, Shinji},
    title = {{Dynamics of Dark Energy}},
    journal = {Int. J. Mod. Phys. D},
    volume = {15},
    pages = {1753-1935},
    year = {2006},
    doi = {10.1142/S021827180600942X}
}

@article{Chevallier2001,
    author = {{Chevallier}, Michel and {Polarski}, David},
    title = {{Accelerating Universes with Scaling Dark Matter}},
    journal = {Int. J. Mod. Phys. D},
    volume = {10},
    pages = {213-223},
    year = {2001},
    doi = {10.1142/S0218271801000822}
}

@article{Linder2003,
    author = {{Linder}, Eric V.},
    title = {{Exploring the Expansion History of the Universe}},
    journal = {Phys. Rev. Lett.},
    volume = {90},
    pages = {091301},
    year = {2003},
    doi = {10.1103/PhysRevLett.90.091301}
}

@article{Kim2005,
    author = {{Kim}, Soo A. and {Liddle}, Andrew R. and {Tsujikawa}, Shinji},
    title = {{Dynamics of assisted quintessence}},
    journal = {Phys. Rev. D},
    volume = {72},
    pages = {043506},
    year = {2005},
    doi = {10.1103/PhysRevD.72.043506}
}

@article{ScalarLambda2025,
    author = {{Sahoo}, Prasanta and {Roy}, Nandan and {Mondal}, Himadri Shekhar},
    title = {{Quintessence Scalar Field and Cosmological Constant: Dynamics of a Multi-component Dark Energy Model}},
    journal = {General Relativity and Gravitation},
    volume = {57},
    pages = {38},
    year = {2025},
    doi = {10.1007/s10714-025-03372-7}
}

@article{Cai2010,
    author = {{Cai}, Yi-Fu and {Saridakis}, Emmanuel N. and {Setare}, Mohammad R. and {Xia}, Jun-Qing},
    title = {{Quintom cosmology: Theoretical implications and observations}},
    journal = {Phys. Rep.},
    volume = {493},
    pages = {1-60},
    year = {2010},
    doi = {10.1016/j.physrep.2010.04.001}
}

@article{Wang2021,
    author = {{Wang}, Ke and {Chen}, Lu},
    title = {{Constraints on multicomponent dark energy from cosmological observations}},
    journal = {Phys. Rev. D},
    volume = {104},
    pages = {023514},
    year = {2021},
    doi = {10.1103/PhysRevD.104.023514}
}

@article{Li2024,
    author = {{Li}, Jia-Lun and {Yang}, Yu-Peng and {Yi}, Shuang-Xi and {Hu}, Jian-Ping and {Qu}, Yan-Kun and {Wang}, Fa-Yin},
    title = {{Standardizing the gamma-ray burst as a standard candle and applying it to cosmological probes: Constraints on the two-component dark energy model}},
    journal = {Astron. Astrophys.},
    volume = {689},
    pages = {A165},
    year = {2024},
    doi = {10.1051/0004-6361/202348542}
}

@article{Chen2026,
    author = {{Chen}, Lu and {Xu}, Peiyuan and {Li}, Guohao and {Han}, Yang},
    title = {{Implications of the two-component dark energy model for Hubble tension}},
    journal = {Int. J. Mod. Phys. D},
    volume = {35},
    pages = {2650044-1038},
    year = {2026},
    doi = {10.1142/S0218271826500446}
}

@article{Amati2006,
    author = {{Amati}, Lorenzo},
    title = {{The E$_{p,i}$-E$_{iso}$ correlation in gamma-ray bursts: updated observational status, re-analysis and main implications}},
    journal = {Mon. Not. Roy. Astron. Soc.},
    volume = {372},
    pages = {233-245},
    year = {2006},
    doi = {10.1111/j.1365-2966.2006.10840.x}
}

@article{WangReview2015,
    author = {{Wang}, F.~Y. and {Dai}, Z.~G. and {Liang}, E.~W.},
    title = {{Gamma-ray burst cosmology}},
    journal = {New Astronomy Reviews},
    volume = {67},
    pages = {1-17},
    year = {2015},
    doi = {10.1016/j.newar.2015.03.001}
}

@article{Liang2008,
    author = {{Liang}, Nan and {Xiao}, Wei Ke and {Liu}, Yuan and {Zhang}, Shuang Nan},
    title = {{A Cosmology-Independent Calibration of Gamma-Ray Burst Luminosity Relations and the Hubble Diagram}},
    journal = {Astrophys. J.},
    volume = {685},
    pages = {354-360},
    year = {2008},
    doi = {10.1086/590903}
}

@article{Demianski2017,
    author = {{Demianski}, Marek and {Piedipalumbo}, Ester and {Sawant}, Disha and {Amati}, Lorenzo},
    title = {{Cosmology with gamma-ray bursts. I. The Hubble diagram through the calibrated E$_{p,I}$-E$_{iso}$ correlation}},
    journal = {Astron. Astrophys.},
    volume = {598},
    pages = {A112},
    year = {2017},
    doi = {10.1051/0004-6361/201628909}
}

@article{Li2023,
    author = {{Li}, Zihao and {Zhang}, Bin and {Liang}, Nan},
    title = {{Testing dark energy models with gamma-ray bursts calibrated from the observational H(z) data through a Gaussian process}},
    journal = {Mon. Not. Roy. Astron. Soc.},
    volume = {521},
    pages = {4406-4413},
    year = {2023},
    doi = {10.1093/mnras/stad838}
}

@article{Wang2017,
    author = {{Wang}, Guo-Jian and {Yu}, Hai and {Li}, Zheng-Xiang and {Xia}, Jun-Qing and {Zhu}, Zong-Hong},
    title = {{Evolutions and Calibrations of Long Gamma-Ray-burst Luminosity Correlations Revisited}},
    journal = {Astrophys. J.},
    volume = {836},
    pages = {103},
    year = {2017},
    doi = {10.3847/1538-4357/aa5b9b}
}

@article{Dainotti2018,
    author = {{Dainotti}, M.~G. and {Amati}, L.},
    title = {{Gamma-ray Burst Prompt Correlations: Selection and Instrumental Effects}},
    journal = {Publications of the Astronomical Society of the Pacific},
    volume = {130},
    pages = {051001},
    year = {2018},
    doi = {10.1088/1538-3873/aaa8d7}
}

@article{Cao2025,
    author = {{Cao}, Shulei and {Ratra}, Bharat},
    title = {{Testing the consistency of new Amati-correlated gamma-ray burst dataset cosmological constraints with those from better-established cosmological data}},
    journal = {JCAP},
    volume = {2025},
    pages = {081},
    year = {2025},
    doi = {10.1088/1475-7516/2025/09/081}
}

@article{Ghirlanda2008,
    author = {{Ghirlanda}, G. and {Nava}, L. and {Ghisellini}, G. and {Firmani}, C. and {Cabrera}, J.~I.},
    title = {{The E$_{peak}$-E$_{iso}$ plane of long gamma-ray bursts and selection effects}},
    journal = {Mon. Not. Roy. Astron. Soc.},
    volume = {387},
    pages = {319-330},
    year = {2008},
    doi = {10.1111/j.1365-2966.2008.13232.x}
}

@article{Cabrera2007,
    author = {{Cabrera}, J.~I. and {Firmani}, C. and {Avila-Reese}, V. and {Ghirlanda}, G. and {Ghisellini}, G. and {Nava}, L.},
    title = {{Spectral analysis of Swift long gamma-ray bursts with known redshift}},
    journal = {Mon. Not. Roy. Astron. Soc.},
    volume = {382},
    pages = {342-355},
    year = {2007},
    doi = {10.1111/j.1365-2966.2007.12374.x}
}

\end{document}